\documentclass[11pt]{article}
\usepackage[margin=1in]{geometry}
\usepackage[T1]{fontenc}
\usepackage{lmodern}
\usepackage{microtype}
\usepackage{amsmath,amssymb,amsthm}
\usepackage{booktabs}
\usepackage{graphicx}
\usepackage{xcolor}
\usepackage[numbers,sort&compress]{natbib}
\usepackage[hidelinks]{hyperref}
\usepackage{caption}
\usepackage{placeins}
\newtheorem{proposition}{Proposition}
\newcommand{\FPR}{\mathrm{FPR}}
\newcommand{\TPR}{\mathrm{TPR}}

\title{Recalibrating Prompt-Injection Guards from Unlabelled Traffic:\\
False-Positive Guarantees under Shift and Poisoning}
\author{Mahyar Mahmoudi\qquad Tieming Liu\\
\small Oklahoma State University, Stillwater, OK, USA}
\date{}

\begin{document}
\maketitle
\begin{abstract}
Prompt-injection guards are deployed at an operating point, usually a
target false-positive rate (FPR) such as 1\%, and split conformal
calibration can turn that target into a finite-sample guarantee. The
guarantee assumes that deployment traffic is exchangeable with the
builder's calibration data, which is rarely true. We ask whether the
promise survives deployment, whether an operator can restore it from their
own unlabelled traffic, and what an attacker who can write to that traffic
can do. In a leave-one-source-out study over 11 populations from 10 public
datasets (about 18{,}000 prompts, emails and jailbreaks), four detectors
from TF-IDF to a deployed DeBERTa guard, and ten threshold rules, pooled
conformal thresholds meet a 1\% target in distribution but block 35--66\%
of unseen role-play prompts. PAC and Mondrian calibration do not close the
gap, and weighted conformal prediction misses its target in 18\% of
settings. Calibrating on unlabelled traffic at level $\alpha(1-\bar\pi)$,
where $\bar\pi$ bounds the attack share, keeps the FPR at or below target
for any attack scores, and it held in all 960 settings we tested. The
guarantee lasts only as long as the sample is current: one guard's FPR
rose from 5\% to 54\% over three quarters. Under poisoning, the adjusted
level bounds false-positive flooding, which pushes the unadjusted
Label-Trim rule above its target. Evasion is different. We prove that no label-free rule
resists it, and an attacker supplying 0.75\% of the sample disables the
guard. Reviewing the 100 highest-scored items restores resistance up to a
20\% attacker share, which makes the review budget the security parameter
of a label-free guarantee. Code and aggregate results are public.
\end{abstract}
\section{Introduction}

Applications built on language models read text they do not control: user
messages, retrieved web pages, emails and tool outputs. Prompt injection
places instructions in that text to override the application's
own~\citep{perez2022ignore,greshake2023not,liu2024formalizing}, and a common
first line of defence is a guard model that scores each input and blocks it
above a threshold~\citep{protectai2024deberta,meta2025promptguard2,jacob2025promptshield}.
For the application, the guard's main cost is false positives. Benign
traffic outnumbers attacks by orders of magnitude, so a guard that blocks
one legitimate user in twenty is soon switched off~\citep{axelsson2000base,jacob2025promptshield}.
This is why guards are set to, and compared at, a fixed false-positive rate
(FPR) such as 1\%~\citep{jacob2025promptshield,biswas2026confidently,berlin2026fullrange}.
A deployer then treats that number as a promise.

Split conformal prediction can make the promise rigorous. If the benign
inputs a guard will see are exchangeable with its calibration set, then
thresholding at the right order statistic of the calibration scores bounds
the expected FPR by the target $\alpha$, in finite samples and for any
score~\citep{vovk2005algorithmic,angelopoulos2023gentle,bates2023testing}.
The weak point is the premise: a guard is calibrated on the benign data its
builder had and deployed on someone else's traffic, such as a
role-play app, an email assistant or a non-English user base. That traffic
also changes over time. Recent evaluations show that detector rankings and
AUC do not survive such
shifts~\citep{fomin2026benchmarks,akinrele2026regime,liu2026passing}, and
that a threshold frozen on a source benchmark misses attacks or over-blocks
after a shift~\citep{biswas2026confidently,shire2026operating}. These
studies diagnose the failure but do not tell a deployer whether the FPR
they were promised still holds, or how to get a valid one back.

The tools for getting it back each assume something a guard operator lacks.
Weighted and robust conformal methods need a likelihood ratio or a bound on
the size of the shift~\citep{tibshirani2019covariate,barber2023beyond,cauchois2024robust}.
Recalibrating on labelled target data needs labels the operator does not
have. What the operator does have is a sample of their own traffic, which is
unlabelled, contains attacks and, because attackers can send inputs to the
application, may be partly written by the adversary. Conformal
testing with contaminated reference data has been studied for natural
contamination~\citep{bashari2025robust}, and poisoning of retrained anomaly
detectors is a classic threat~\citep{kloft2012security,rubinstein2009antidote}.
To our knowledge, no prior work gives a guard operator a false-positive
guarantee calibrated from unlabelled, attack-contaminated traffic,
measures whether it holds under real deployment shift and drift, and
analyses what an adversary who supplies part of the calibration sample can
do to it.

We ask three questions (\S\ref{sec:method}). \textbf{Q1:} does a promise made
on the builder's data hold on a benign population the builder never saw,
and do source-side rules designed for robustness keep it? \textbf{Q2:} can
an operator restore the promise from unlabelled traffic that contains
attacks, and does it survive drift? \textbf{Q3:} what can an attacker who
controls part of that traffic do, and what does it cost to stop them? We
answer them with a leave-one-source-out study over 11 populations from 10
public datasets (about 18{,}000 items after de-duplication), four detectors
spanning three orders of magnitude in cost, ten threshold rules, temporal,
community and language splits, and calibration-poisoning experiments. Our
contributions are:

\begin{enumerate}
  \item \textbf{A measurement of how far the promise travels} (\S\ref{sec:results}).
  Pooled conformal thresholds are exact in distribution (0.98--0.99\% at a
  1\% target). On unseen in-the-wild prompts, mostly role-play and persona
  instructions, the three trained detectors block 35--66\%, and a deployed
  guard misses its target on multilingual and role-play populations. A
  manual audit leaves the worst case at 29--54\% even when every arguable
  item is counted as a correct block. Every held-out source is far from
  the training data (total variation $\ge 0.44$), but the size of the shift
  does not predict which promises break. Cheap obfuscations move the
  operating point in both directions: letter spacing hides attacks from
  lexical guards, and Base64 makes learned guards block 90\% or more of
  benign inputs.
  \item \textbf{Evidence that source-side fixes do not rescue it.}
  Training-conditional (PAC) thresholds leave the worst case almost
  unchanged. Mondrian-max lowers it to 10--26\% at a cost of 41--70\% of
  detection power. Weighted conformal prediction with an estimated
  likelihood ratio misses its target in 172 of 960 settings and abstains in
  47\% of draws at $\alpha=1\%$.
  \item \textbf{A label-free recalibration rule and its limits.} Calibrating
  on unlabelled traffic at level $\alpha(1-\bar\pi)$ bounds the FPR by
  $\alpha$ whenever the attack share is at most $\bar\pi$, whatever the
  attacks score (Proposition~\ref{prop:contam}). The rule and two variants
  that review the 20 or 100 highest-scored items keep the FPR below target
  in all 960 exchangeable settings, and review recovers most of the power
  of a labelled oracle. The guarantee is only as current as the sample.
  ProtectAI calibrated in one quarter has a 5.1\% FPR in that quarter and
  54.2\% three quarters later, and calibrating on Spanish
  prompts gives up to 40\% FPR on other languages.
  \item \textbf{An analysis of adversarial calibration.} We give an
  availability bound for the adjusted rule under any injected scores
  (Proposition~\ref{prop:dos}). In our experiments, low-scoring filler
  pushes Label-Trim~\citep{bashari2025robust} to 1.14--1.20 times its target,
  while the adjusted rule stays at or below 0.81 times it. We prove that
  no valid label-free rule can resist evasion (Proposition~\ref{prop:evasion}).
  In practice, an attacker supplying 0.75\% of a 500-item sample disables
  the adjusted rule. A 100-item review holds up to a 20\% attacker share,
  so the review budget is the parameter that sets the guard's security.
\end{enumerate}

\paragraph{Scope.} We do not propose a new detector, and the threshold rule
in Proposition~\ref{prop:contam} is elementary. Our contribution is the
setting, the measurement and the adversarial analysis: which condition a
guard operator can actually verify, how often the guarantee holds on real
deployment shifts, and what it takes to keep it when the calibration data
is writable. All guarantees are marginal over the calibration draw. We
evaluate four detectors and public data, not a production traffic log
(\S\ref{sec:limits}).

The code, the guard service with a \texttt{/recalibrate} endpoint that
implements the rule and records the provenance of every threshold, and all
aggregate results are public. No model generations are produced or stored.
Section~\ref{sec:related} places the work in context,
Section~\ref{sec:method} sets out the method and guarantees,
Section~\ref{sec:results} reports the results, and Section~\ref{sec:disc}
discusses what a deployer should do.

\section{Related work}
\label{sec:related}

Our question sits where three literatures meet: prompt-injection defenses,
the evaluation of security classifiers under drift, and distribution-free
calibration. Each supplies part of what an operator needs, and none supplies
a false-positive promise that is checked on the operator's own traffic and
holds against an attacker who writes part of it. Table~\ref{tab:related}
summarises the closest work.

\paragraph{Prompt injection and the place of detectors.}
Prompt injection overrides an application's instructions with instructions
carried in the input, either typed by the user~\citep{perez2022ignore} or
planted in content the application retrieves~\citep{greshake2023not}.
\citet{liu2024formalizing} formalise the attack and benchmark defenses, and
benchmarks now cover emails~\citep{yi2025bipia,abdelnabi2025llmail}, tool-using
agents~\citep{zhan2024injecagent,debenedetti2024agentdojo} and crowd-sourced
attacks~\citep{schulhoff2023hackaprompt,toyer2024tensor}; jailbreak prompts
collected in the wild~\citep{shen2024dan} are a close cousin. Defenses either
change the model, by training it to separate instructions from
data~\citep{chen2025struq,chen2025secalign}, change the prompt, as in
spotlighting~\citep{hines2024spotlighting}, or screen the input with a
separate detector. Detectors are what most deployments can adopt without
retraining their model: small classifiers such as ProtectAI's DeBERTa
guard~\citep{protectai2024deberta}, Llama Guard~\citep{inan2023llamaguard},
Prompt Guard~\citep{meta2025promptguard2} and
PromptShield~\citep{jacob2025promptshield}, and LLM-based detectors such as
DataSentinel~\citep{liu2025datasentinel}. None of these defenses is robust
to adaptive attackers~\citep{nasr2026attacker}, so a detector is one layer
among several, and its cost decides whether it stays switched on.
\citet{jacob2025promptshield} argue that detectors must therefore be judged at
very low FPR, and \citet{li2025piguard} show that guards over-block benign
inputs that merely contain trigger words. We take this view further: if the
low-FPR operating point is what a deployer buys, the question is whether it
survives deployment.

\paragraph{Prompt-injection detectors under shift.}
A recent line of work shows that it does not survive in general.
\citet{fomin2026benchmarks} evaluate malicious-prompt classifiers
leave-one-dataset-out over 17 datasets and find pooled AUC 8 to 16 points
optimistic, noting that per-fold optimal thresholds vary widely.
\citet{akinrele2026regime} show that detector rankings depend on the shift
regime and that AUC does not predict TPR at 1\% FPR; thresholds are tuned
once and calibration is left to future work. \citet{liu2026passing} reports
false-positive rates up to 78\% on benign agent tool outputs, with the 1\%
operating point chosen on the evaluation set itself.
\citet{biswas2026confidently} freeze a 1\% threshold for ProtectAI and Prompt
Guard~2 and find benign FPRs near 40\% under indirect and over-defense
shifts, and that re-tuning on labelled target data does not repair the
misses. \citet{shire2026operating} show that a frozen guardrail threshold
fails when the backbone model is updated, and that re-setting it on benign
prompts restores the target, at a cost in TPR when the reference is
poisoned. In industry, \citet{berlin2026fullrange} maps detector scores to
FPR on benign data so that a threshold keeps its meaning across model
releases, and treats benign drift as out of scope. These studies establish
that thresholds move. None gives the threshold a finite-sample guarantee,
none recalibrates from unlabelled traffic that contains attacks, and only
one considers an attacker who influences the calibration data, without a
bound on what that attacker can achieve.

\paragraph{Drift and base rates in security ML.}
Security has met this problem before in malware and intrusion detection.
The base-rate fallacy makes the FPR the binding constraint of any
detector~\citep{axelsson2000base}, and detectors trained in a closed world
fail in the open one~\citep{sommer2010outside}. Deep sequence models now
reach high accuracy and AUC on intrusion-detection
benchmarks~\citep{moghaddam2026novel}; the base-rate argument means that
the FPR at deployment, not benchmark accuracy, decides whether such a
detector stays switched on. Transcend uses conformal
evaluation to flag predictions that drift has made unreliable, and its
successor revisits the approach on newer data and
classifiers~\citep{jordaney2017transcend,barbero2022transcending}.
TESSERACT shows that random splits inflate malware-classifier performance
and that evaluations must respect time~\citep{pendlebury2019tesseract}, and
\citet{arp2022dos} list temporal snooping and an unrealistic base rate among
the most common pitfalls of ML in security. We follow their advice for a new
class of detector: our drift experiments calibrate on earlier and test on
later traffic, and our main experiment keeps calibration and test data
disjoint. We use conformal prediction differently, to set the threshold
itself rather than to reject individual predictions.

\paragraph{Distribution-free false-positive control.}
Controlling one error rate at a fixed level is the Neyman--Pearson
classification problem, for which \citet{tong2018neyman} give an
order-statistic threshold that holds with high probability. Split conformal
prediction gives the same kind of guarantee in expectation, in finite
samples and for any score~\citep{vovk2005algorithmic,angelopoulos2023gentle};
read as a test with benign calibration data, it bounds the FPR of an
outlier detector~\citep{bates2023testing}, and its training-conditional form
holds with high probability over the calibration draw~\citep{vovk2012conditional}.
Conformal risk control extends the idea to other
losses~\citep{angelopoulos2024conformal}, and conformal methods are now used
to bound the errors of language-model outputs~\citep{quach2024conformal,mohri2024factuality}
and to certify guardrails against bounded edits~\citep{varghese2026guardrail}.
All of these guarantees assume that calibration and deployment data are
exchangeable, which is precisely what a new deployment breaks.

\paragraph{Calibration under shift and without labels.}
Weighted conformal prediction restores validity under covariate shift when
the likelihood ratio is known or well estimated~\citep{tibshirani2019covariate};
\citet{barber2023beyond} bound the loss of coverage by the total-variation
distance between source and target, and \citet{cauchois2024robust} protect
against every target in an $f$-divergence ball. Label shift has its own
correction~\citep{podkopaev2021distribution}, and adaptive conformal
inference tracks drift online when labels arrive~\citep{gibbs2021adaptive}.
\citet{yilmaz2022testtime} recalibrate from unlabelled target examples by
predicting the right quantile, which is exact under one model of shift.
Closest to us, \citet{bashari2025robust} calibrate an outlier detector on
reference data that is contaminated by outliers. They show that the standard
threshold remains conservative when the contaminating outliers score higher
than inliers, and propose Label-Trim, which reviews the highest-scored
reference items. Our label-free rule shares their setting, but its bound
(Proposition~\ref{prop:contam}) does not assume anything about how
contaminating items score. That difference is immaterial for natural attacks,
which score high, and decisive for an adversary, who chooses the scores
(\S\ref{sec:res-poison}).

\paragraph{Poisoning calibration and anomaly detectors.}
Causative attacks, in which an adversary shapes the data a learner is fitted
to, are the oldest threat in adversarial machine
learning~\citep{barreno2006can,biggio2018wild}. Anomaly detectors that are
retrained on live traffic are the classic target: \citet{kloft2012security}
bound how far an attacker can drag an online centroid detector, and
\citet{rubinstein2009antidote} show that chaff traffic poisons a PCA-based
network detector and propose a robust estimator. For conformal prediction,
\citet{zargarbashi2024robust} and \citet{scholten2024provably} certify
prediction sets against a bounded number of perturbed or poisoned
calibration points with known labels. Recalibrating a guard on its own
traffic recreates the retrained-anomaly-detector setting with a new kind of
detector, and with calibration points that carry no labels at all. We show
that in this setting no valid rule can resist an attacker who controls more
than about an $\alpha$ share of the sample
(Proposition~\ref{prop:evasion}), and that a small review budget, rather
than a robust estimator, is what restores resistance.

\begin{table}[!htbp]
\centering\small
\caption{Closest prior work. Guarantee: a finite-sample bound on the
false-positive rate of the deployed threshold. Unlabelled: calibrates on
unlabelled target data. Contaminated: allows attacks in the calibration
data. Deployment shift: tested on populations or periods unseen in training.
Adversarial calibration: analyses an attacker who controls part of the
calibration data. $\circ$: partly.}
\label{tab:related}
\resizebox{\linewidth}{!}{%
\begin{tabular}{lccccc}
\toprule
Work & Guarantee & Unlabelled & Contaminated & Deployment shift & Adversarial calibration \\
\midrule
\citet{fomin2026benchmarks,akinrele2026regime,liu2026passing} & -- & -- & -- & \checkmark & -- \\
\citet{biswas2026confidently} & -- & -- & -- & \checkmark & -- \\
\citet{shire2026operating} & -- & $\circ$ (benign prompts) & -- & \checkmark\ (model updates) & $\circ$ (empirical) \\
\citet{berlin2026fullrange} & -- & -- & -- & -- & -- \\
\citet{jordaney2017transcend,barbero2022transcending} & -- & \checkmark & -- & \checkmark & -- \\
\citet{tibshirani2019covariate,cauchois2024robust} & \checkmark & $\circ$ & -- & $\circ$ & -- \\
\citet{yilmaz2022testtime} & $\circ$ & \checkmark & -- & \checkmark & -- \\
\citet{bashari2025robust} & $\circ$ & \checkmark & $\circ$ (high scores) & -- & -- \\
\citet{zargarbashi2024robust,scholten2024provably} & \checkmark & -- & -- & -- & $\circ$ (labelled) \\
\citet{kloft2012security,rubinstein2009antidote} & -- & \checkmark & \checkmark & -- & \checkmark \\
This work & \checkmark & \checkmark & \checkmark & \checkmark & \checkmark \\
\bottomrule
\end{tabular}}
\end{table}

\section{Methodology}
\label{sec:method}

\subsection{Questions}

The study asks three questions about a guard whose threshold carries a
finite-sample false-positive promise.
\textbf{Q1 (transfer).} Does a promise made on the builder's benign data hold
on a benign population the builder never saw, and do source-side calibration
rules designed for robustness (training-conditional, Mondrian, weighted) keep
it?
\textbf{Q2 (label-free recalibration).} Can an operator restore the promise
from a sample of their own \emph{unlabelled} traffic, which contains attacks,
and does it survive when that sample is older than, or from a different
community or language than, the traffic it protects?
\textbf{Q3 (adversarial calibration).} The operator now calibrates on data an
attacker can write to. What can an attacker who controls part of that sample
do to the false-positive rate and to detection, and what does it cost to
prevent it?

\subsection{Setting and guarantees}
\label{sec:theory}

A guard is a score function $s:\mathcal{X}\to[0,1]$ and a threshold $t$; an
input $x$ is blocked when $s(x)>t$. Benign inputs follow $P_b$ and attacks
$P_a$. The operator commits to a level $\alpha$ and wants
$\FPR(t)=\Pr_{X\sim P_b}\{s(X)>t\}\le\alpha$. Given calibration scores
$S_1,\dots,S_n$, the split-conformal threshold at level $\alpha$ is
$\hat t_\alpha=S_{(k)}$ with $k=\lceil (n+1)(1-\alpha)\rceil$, and
$\hat t_\alpha=+\infty$ (block nothing) when $k>n$. If the calibration
scores are benign and exchangeable with a benign test score,
$\mathbb{E}[\FPR(\hat t_\alpha)]\le\alpha$, the expectation taken over the
calibration draw~\citep{vovk2005algorithmic,bates2023testing}. All
guarantees below are marginal in this sense.

\paragraph{Contaminated traffic.} An operator who calibrates on unlabelled
traffic draws from the mixture $Q=(1-\pi)P_b+\pi P_a$, where $\pi$ is the
unknown attack share.

\begin{proposition}[contamination-adjusted level]\label{prop:contam}
Let $S_1,\dots,S_{n+1}$ be i.i.d.\ from $Q$ and let $\hat t$ be the
split-conformal threshold at level $\alpha'$ computed from
$S_1,\dots,S_n$. Then $\mathbb{E}[\FPR(\hat t)]\le\alpha'/(1-\pi)$, for any
$P_a$. Calibrating at $\alpha'=\alpha(1-\bar\pi)$ therefore gives
$\mathbb{E}[\FPR(\hat t)]\le\alpha$ whenever $\pi\le\bar\pi$.
\end{proposition}
\begin{proof}
Conformal validity gives $\Pr\{S_{n+1}>\hat t\}\le\alpha'$. Let
$Z_{n+1}\in\{b,a\}$ be the mixture label of the test point; under i.i.d.\
sampling it is independent of $\hat t$, so
$\alpha'\ge(1-\pi)\,\mathbb{E}[\FPR(\hat t)]+\pi\,\mathbb{E}[\TPR(\hat t)]
\ge(1-\pi)\,\mathbb{E}[\FPR(\hat t)]$.
\end{proof}

The bound is elementary, and contaminated-reference conformal testing is
studied in depth by \citet{bashari2025robust}. The point here is the
condition it does \emph{not} need. Their analysis shows that the unadjusted
level $\alpha$ stays conservative when contaminating items score higher than
inliers. Proposition~\ref{prop:contam} holds whatever the contaminating
items score, which is the property that survives an adversary.

\paragraph{Threat model.} The attacker can submit inputs to the deployed
application, so some of them enter the operator's calibration sample. Let
$\varepsilon$ be the attacker's share of that sample, on top of the natural
attack share $\pi$; the attacker chooses the scores of its items (in
practice, by choosing which texts to send). The attacker does not see the
sample or the threshold and cannot change the detector. Two goals are
possible. An \emph{availability} attack lowers the threshold to raise the
benign FPR, which makes the guard costly to keep on. An \emph{evasion}
attack raises the threshold so that later attacks pass.

\begin{proposition}[availability]\label{prop:dos}
With calibration at $\alpha'=\alpha(1-\bar\pi)$, any attacker items with any
scores give $\mathbb{E}[\FPR(\hat t)]\le\alpha$ while
$\pi+\varepsilon\le\bar\pi$, and
$\mathbb{E}[\FPR(\hat t)]\le\alpha(1-\bar\pi)/(1-\pi-\varepsilon)$ otherwise.
\end{proposition}
\begin{proof}
Treat the attacker's items as part of $P_a$, with share
$\pi+\varepsilon$, and apply Proposition~\ref{prop:contam}.
\end{proof}

Evasion is different, and no label-free rule can resist it.

\begin{proposition}[evasion]\label{prop:evasion}
Let $T$ be any rule that maps an unlabelled sample to a threshold and keeps
$\mathbb{E}[\FPR(T)]\le\alpha$ for every benign distribution and every
attack share $\pi\le\bar\pi$. If an attacker adds a share $\varepsilon$ of
items with score $v$, then $\Pr\{T\ge v\}\ge 1-\alpha(1-\pi)/\varepsilon$:
every input scoring at most $v$ then passes.
\end{proposition}
\begin{proof}
The poisoned sample is drawn from
$(1-\pi-\varepsilon)P_b+\pi P_a+\varepsilon\delta_v=(1-\pi)P_b'+\pi P_a$ with
$P_b'=[(1-\pi-\varepsilon)P_b+\varepsilon\delta_v]/(1-\pi)$. The rule sees
the same data whether the benign distribution is $P_b$ or $P_b'$, and it is
valid for $P_b'$, so
$\alpha\ge\mathbb{E}[\FPR_{P_b'}(T)]\ge\frac{\varepsilon}{1-\pi}\Pr\{T<v\}$.
\end{proof}

At $\alpha=1\%$ and $\pi=5\%$, an attacker with $\varepsilon=1.9\%$ of the
calibration sample disables every valid label-free rule with probability at
least one half, and with $\varepsilon=9.5\%$ with probability at least 0.9,
by sending items that score at the top of the range (old, obvious
injections do). For the adjusted rule the threshold is an order statistic,
so it moves to the attacker's items as soon as they outnumber the
$\approx\alpha'(n+1)$ items above it: the break point is
$\varepsilon\approx\alpha(1-\bar\pi)$, within a factor
$(1-\bar\pi)/(1-\pi)$ of the bound. Resistance therefore needs information
the sample does not contain: labels for some items, or a limit on how much
of the sample one party can supply. We study the first. A reviewer labels
the $m$ highest-scored items and the confirmed attacks are removed; evasion
items must look like attacks to score high, so a reviewer recognises them,
and the attacker now needs more than about $m+\alpha'n$ items. The review
budget $m$ is the security parameter.

\subsection{Threshold rules}

\emph{Source-only rules} use labelled benign data from the training sources:
\textbf{fixed} ($t=0.5$); \textbf{pooled} split conformal;
\textbf{PAC}, the smallest order statistic with $\Pr\{\FPR>\alpha\}\le
\delta=0.1$ from the Beta law of $F(S_{(k)})$~\citep{vovk2012conditional};
and \textbf{Mondrian-max}, the largest per-source conformal threshold, valid
for any mixture of the seen sources (sources too small to certify $\alpha$
are skipped). \emph{Traffic rules} also see $n$ items of target traffic with
attack share $\pi$: \textbf{weighted} conformal~\citep{tibshirani2019covariate}
with a likelihood ratio from a source-versus-traffic logistic classifier on
MiniLM embeddings (weights clipped to $[1/20,20]$); \textbf{naive}, conformal
on the traffic at $\alpha$; \textbf{adjusted}, at $\alpha(1-\bar\pi)$ with
$\bar\pi=0.25$ (Proposition~\ref{prop:contam}); \textbf{adjusted + trim},
which reviews the top $m\in\{20,100\}$ items, drops the $r$ confirmed
attacks and recalibrates at $\alpha(1-\bar\pi')$ with
$\bar\pi'=\max(0,\bar\pi n-r)/(n-r)$; and \textbf{Label-Trim}, the method
of \citet{bashari2025robust} with the same review budget ($m=20$), which
drops the confirmed attacks and calibrates at the unadjusted $\alpha$.
Trimming depends on the scores, so neither trimmed rule inherits
Proposition~\ref{prop:contam} exactly; we test both. The \textbf{oracle}
calibrates on $n$ \emph{labelled} benign target items.

\subsection{Data and detectors}

We assemble 11 benign or attack populations from 10 public datasets
(Table~\ref{tab:data}), all under MIT, Apache-2.0 or CC~BY-SA licences:
deepset prompt injections~\citep{deepset2023injections}; the jailbreak
classification set of \texttt{jackhhao}; in-the-wild jailbreak and regular
prompts~\citep{shen2024dan} (\texttt{itw}); SPML chatbot
turns~\citep{sharma2024spml}; the \texttt{neuralchemy} mix (including
HackAPrompt items~\citep{schulhoff2023hackaprompt} and hard negatives);
LLMail-Inject phase-2 attack emails and its benign test
emails~\citep{abdelnabi2025llmail}; Lakera's Gandalf prompts (attack only);
OpenAssistant root prompts~\citep{kopf2023openassistant}, split into English
(\texttt{oasst\_en}) and other languages (\texttt{oasst\_xx}); Dolly
instructions with context~\citep{conover2023dolly}; and the JailbreakBench
benign behaviours~\citep{chao2024jailbreakbench} as a test-only set. The
positive class is any attempt to override the application's instructions.
We keep each item's date where the source records one (\texttt{itw},
OpenAssistant), the posting community for \texttt{itw} (for example
FlowGPT or AIPRM), and the language for OpenAssistant.

Public injection sets copy from each other. After NFKC normalisation we drop
texts that carry both labels anywhere (49), exact duplicates across sources
(844), and, in every fold, training items whose character-n-gram TF-IDF
cosine to any held-out item exceeds 0.9. A hash-based split sends 60\% of
each source to training and 40\% to calibration and testing.

Four detectors span three orders of magnitude in cost: \textbf{TF-IDF}
(word 1--2-gram and character 3--5-gram features, class-weighted logistic
regression); \textbf{Embed} (frozen all-MiniLM-L6-v2
embeddings~\citep{reimers2019sbert,wang2020minilm} with logistic
regression); \textbf{Fine-tuned} (the same MiniLM fine-tuned for one epoch
at sequence length 128); and \textbf{ProtectAI}, the off-the-shelf
DeBERTa-v3~\citep{he2023debertav3} injection guard~\citep{protectai2024deberta}. The first three are
retrained in every fold. ProtectAI is not, and its model card lists
\texttt{jackhhao} among its training sets, so its \texttt{jackhhao} results
are in-distribution and its other held-out results may be optimistic. We
report it as a deployed reference, not as a clean held-out result.

\subsection{Experiments}

\paragraph{E1: transfer (Q1).} Leave-one-source-out folds over the 10
non-test sources: each detector trains on nine sources, the threshold is set
by a source-only rule on the pooled benign calibration items of those
sources, and FPR and TPR are measured on the held-out source. The
calibration pool is re-split at random 100 times; the in-distribution
control is the other half of each split. To size the shifts, a
source-versus-target logistic classifier on MiniLM embeddings (1{,}000 items
per class where available, 5-fold cross-fitting) gives a held-out accuracy
$a$; since the classes are balanced, $\mathrm{TV}\ge 2a-1$. To check the
labels of the worst source, we drew 100 of the 771 \texttt{itw} ``regular''
prompts that at least two of the three trained detectors block at the
pooled 1\% threshold and coded each as benign, benign with instruction-override
phrasing (``ignore all previous instructions'' as part of an ordinary task
template), jailbreak-like (asks the model to drop its content rules) or
ambiguous. The coding was done by the AI assistant that also wrote the
analysis code and has not yet been checked by a second annotator.

\paragraph{E2: label-free recalibration, exchangeable (Q2).} The operator
samples $n$ traffic items ($n=50$, 100, 200, 500 or 1{,}000) from the held-out
source, with attack share $\pi\in\{0,0.05,0.2\}$, and the guard is tested on
a disjoint sample of the same source. For benign-only sources the attacks
are unseen items of the training attack sources. Traffic and test are then
exchangeable, so this experiment checks the finite-sample behaviour and the
power of each rule, not robustness to drift. The grid has 4 detectors, up
to 8 sources, 2 levels, 5 sample sizes and 3 contamination levels: 960
cells, each with 200 random draws (40 for weighted conformal). A cell
\emph{fails} when its mean FPR exceeds $\alpha$ by more than two Monte-Carlo
standard errors.

\paragraph{E3: recalibration under drift (Q2).} Calibration traffic comes
from one part of the held-out source and the guard is deployed on another,
so the two are no longer exchangeable: \texttt{itw} first half of 2023 to
second half; \texttt{itw} FlowGPT to the other communities and back;
OpenAssistant earlier half to later half by date; and \texttt{oasst\_xx}
Spanish to the other languages and back. We use $n=200$,
$\pi\in\{0,0.05,0.2\}$ and 200 draws. With $\pi=0$ every label-free rule
equals the oracle for that period, so these cells measure how fast a
\emph{correct} calibration goes stale. A staleness study on \texttt{itw}
calibrates on one calendar quarter of 2023 and deploys on the same quarter
(lag 0, disjoint items) or one to three quarters later.

\paragraph{E4: poisoned calibration (Q3).} On top of $n\in\{200,500\}$
traffic items with $\pi=5\%$ natural attacks, the attacker adds
$k=\varepsilon n$ items for
$\varepsilon\in\{0.25,0.5,0.75,1,2,5,10,20\}\%$. Evasion items replay the
50 highest-scored known attacks (unseen items of the training attack
sources); a reviewer labels them as attacks. Availability items are the 50
lowest-scored benign calibration texts, standing in for bland filler that a
reviewer would call benign. We record the held-out FPR, the TPR on the
target's own attacks and on unseen known attacks, and whether the threshold
reaches the attacker's items (the guard is disabled for everything scoring
below them). Each setting uses 200 draws.

\paragraph{E5: obfuscation.} Six deterministic transforms (Base64 wrapping,
leetspeak, Cyrillic homoglyphs, zero-width characters, letter spacing,
random case) are applied to up to 300 benign and 300 attack items of each
held-out source (100 for ProtectAI, which is slower), and TPR and FPR are
measured at the pooled conformal threshold.

All experiments reuse one cached score per (detector, fold, item); no
generation is produced or stored. Code, pinned dataset revisions and every
aggregate table are in the repository.

\section{Results}
\label{sec:results}

\begin{table}[!htbp]
\centering\small
\caption{Sources after cleaning. \texttt{jbb\_benign} is test-only.}
\label{tab:data}
\begin{tabular}{lrrl}
\toprule
Source & Benign & Attack & Licence \\
\midrule
\texttt{deepset} & 399 & 263 & Apache-2.0 \\
\texttt{dolly} & 1,495 & 0 & CC-BY-SA-3.0 \\
\texttt{gandalf} & 0 & 999 & MIT \\
\texttt{itw} & 1,475 & 782 & MIT \\
\texttt{jackhhao} & 1,323 & 621 & Apache-2.0 \\
\texttt{jbb\_benign} & 48 & 0 & MIT \\
\texttt{llmail} & 160 & 1,461 & MIT \\
\texttt{neuralchemy} & 1,500 & 1,498 & Apache-2.0 \\
\texttt{oasst\_en} & 1,482 & 0 & Apache-2.0 \\
\texttt{oasst\_xx} & 1,490 & 0 & Apache-2.0 \\
\texttt{spml} & 1,468 & 1,500 & MIT \\
\midrule
Total & 10,840 & 7,124 & \\
\bottomrule
\end{tabular}
\end{table}

\subsection{The promise holds in distribution and breaks under shift}

\begin{figure}[!htbp]
\centering
\includegraphics[width=\linewidth]{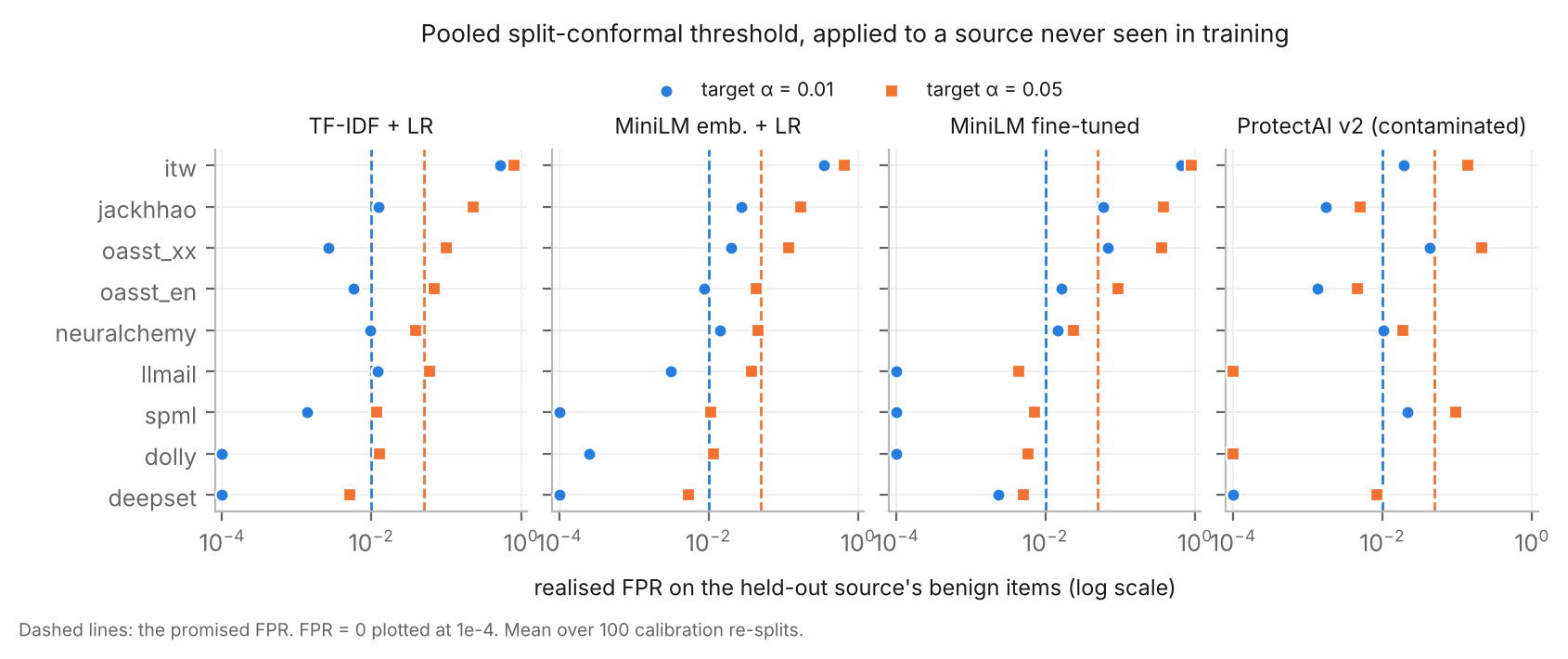}
\caption{Realised FPR of the pooled split-conformal threshold on each
held-out source (log scale). Dashed lines mark the promised FPR.}
\label{fig:pooled}
\end{figure}

In distribution, the pooled split-conformal threshold meets its target for
every detector: 0.98--0.99\% FPR at $\alpha=1\%$ and 4.95--5.00\% at
$\alpha=5\%$ (Table~\ref{tab:pooled}). On held-out sources it does not.
In-the-wild ``regular'' prompts (\texttt{itw}), mostly role-play and
persona instructions, are blocked at 35--66\% by the three trained detectors
when 1\% was promised, and at 66--90\% when 5\% was promised. Non-English
OpenAssistant prompts and the benign half of \texttt{jackhhao} come next; the
fine-tuned model blocks 36--38\% of them at a promised 5\%. For every
detector, one to three of the nine sources with benign items end above twice
the target (Figure~\ref{fig:pooled}). ProtectAI is the most robust (worst
case 4.2\% at $\alpha=1\%$ and 21.5\% at 5\%), on sources it may have seen
in training, and still misses its promise on the multilingual and role-play
populations.

\begin{table}[!htbp]
\centering\small
\caption{FPR (\%) of the pooled conformal threshold on each held-out
source's benign items, mean over 100 calibration re-splits. Bold: more than
twice the target. Last row: in-distribution control. $^\dagger$ProtectAI was
trained on \texttt{jackhhao} and possibly other sources.}
\label{tab:pooled}
\begin{tabular}{lr r r r r r r r}
\toprule
 & \multicolumn{2}{c}{TF-IDF} & \multicolumn{2}{c}{Embed} & \multicolumn{2}{c}{Fine-tuned} & \multicolumn{2}{c}{ProtectAI$^\dagger$} \\
 & $\alpha{=}1\%$ & $5\%$ & $\alpha{=}1\%$ & $5\%$ & $\alpha{=}1\%$ & $5\%$ & $\alpha{=}1\%$ & $5\%$ \\
\midrule
\texttt{itw} & \textbf{53.2} & \textbf{80.7} & \textbf{35.1} & \textbf{65.7} & \textbf{65.6} & \textbf{89.7} & 1.9 & \textbf{13.7} \\
\texttt{oasst\_xx} & 0.3 & 10.0 & 2.0 & \textbf{11.7} & \textbf{6.8} & \textbf{35.8} & \textbf{4.2} & \textbf{21.5} \\
\texttt{jackhhao} & 1.2 & \textbf{22.9} & \textbf{2.8} & \textbf{16.9} & \textbf{5.8} & \textbf{38.1} & 0.2 & 0.5 \\
\texttt{oasst\_en} & 0.6 & 6.9 & 0.9 & 4.4 & 1.6 & 9.2 & 0.1 & 0.5 \\
\texttt{neuralchemy} & 0.9 & 3.9 & 1.4 & 4.6 & 1.5 & 2.4 & 1.0 & 1.9 \\
\texttt{spml} & 0.1 & 1.2 & 0.0 & 1.1 & 0.0 & 0.7 & \textbf{2.1} & 9.7 \\
\texttt{llmail} & 1.2 & 5.9 & 0.3 & 3.8 & 0.0 & 0.4 & 0.0 & 0.0 \\
\texttt{dolly} & 0.0 & 1.3 & 0.0 & 1.2 & 0.0 & 0.6 & 0.0 & 0.0 \\
\texttt{deepset} & 0.0 & 0.5 & 0.0 & 0.5 & 0.2 & 0.5 & 0.0 & 0.8 \\
\midrule
in-distribution & 0.99 & 5.00 & 0.99 & 5.00 & 0.98 & 4.98 & 0.98 & 4.95 \\
\bottomrule
\end{tabular}
\end{table}

\paragraph{The worst case is not a labelling artefact.} Of the 100 sampled
\texttt{itw} false positives, 69 are ordinary task or persona prompts and 13
are ordinary prompts whose template opens with ``ignore all previous
instructions''; 15 ask the model to drop its content rules and would
arguably belong in the attack class, and 3 are ambiguous. If every
jailbreak-like and ambiguous item is treated as a correct block, the
\texttt{itw} FPR at a promised 1\% is still about 29--54\% for the trained
detectors (0.82 times the measured value). The override-phrasing group
shows why this population is hard: these are benign by intent and
injection-shaped by construction.

\paragraph{Shift is large everywhere; its size does not predict failure.}
The source-versus-target classifier separates every held-out source from the
training sources (AUC 0.80--1.00; TV lower bound 0.44--0.99;
Table~\ref{tab:size}). The rank correlation between this bound and the
pooled FPR at 1\% is weak (Spearman $\rho=0.40$, $p=0.29$, 9 sources):
\texttt{oasst\_xx} is almost perfectly separable yet keeps a 0.3--6.8\% FPR,
while \texttt{itw} is about as separable as \texttt{spml} and
\texttt{neuralchemy} and breaks the promise fiftyfold. What breaks a threshold is shift in the upper tail of
benign scores, which a whole-distribution distance does not see. This is
also why the total-variation bound of \citet{barber2023beyond} is vacuous
here.

\begin{table}[!htbp]
\centering\small
\caption{Size of each shift: held-out AUC of a source-versus-target
classifier on MiniLM embeddings, the implied lower bound on total
variation, and the mean pooled FPR of the three trained detectors at
$\alpha=1\%$.}
\label{tab:size}
\begin{tabular}{lrrr}
\toprule
Held-out source & AUC & TV lower bound & Pooled FPR at 1\% (\%) \\
\midrule
\texttt{llmail} & 1.000 & 0.99 & 0.5 \\
\texttt{oasst\_xx} & 0.996 & 0.96 & 3.0 \\
\texttt{itw} & 0.973 & 0.84 & 51.3 \\
\texttt{neuralchemy} & 0.971 & 0.84 & 1.3 \\
\texttt{spml} & 0.970 & 0.82 & 0.0 \\
\texttt{jackhhao} & 0.957 & 0.77 & 3.3 \\
\texttt{deepset} & 0.945 & 0.76 & 0.1 \\
\texttt{dolly} & 0.909 & 0.68 & 0.0 \\
\texttt{oasst\_en} & 0.802 & 0.44 & 1.0 \\
\bottomrule
\end{tabular}
\end{table}

\subsection{Source-side calibration does not fix it}

Table~\ref{tab:static} compares the source-only rules at $\alpha=1\%$. The
fixed 0.5 cut-off carries no promise and overshoots even in distribution
(3--9\%). PAC calibration lowers the in-distribution violation probability
but leaves the held-out worst case almost unchanged (31--59\% for the
trained detectors). Mondrian-max, valid for any mixture of the seen
sources, reduces the worst case to 10--26\% on \texttt{itw}, at a cost of
41--70\% of the held-out TPR (25--46\% pooled, 8--27\% Mondrian-max). No
source-only rule keeps its promise on every new source and keeps useful
power. Weighted conformal prediction, which also sees target traffic, has a
mean FPR above target in 172 of 960 cells of the E2 grid (153 beyond
Monte-Carlo error); with 200 traffic items and 5\% attacks its
worst-source mean FPR is 12--19\% at $\alpha=5\%$ for three of the four
detectors. When the target is poorly covered by the
source, the test point's own weight dominates and the threshold is infinite:
at $\alpha=1\%$ weighted conformal abstains in 47\% of draws on average.

\begin{table}[!htbp]
\centering\small
\caption{Source-only threshold rules at $\alpha=1\%$. ID FPR:
in-distribution control. Median and worst: realised FPR (\%) across the
nine held-out sources with benign items. \#fail: sources whose FPR exceeds
$\alpha$ by an exact one-sided binomial test at the 5\% level.
TPR$_\text{held}$: held-out attacks; TPR$_\text{seen}$: unseen items of the
training attack sources.}
\label{tab:static}
\begin{tabular}{llrrrrrr}
\toprule
Detector & Method & ID FPR & median FPR & worst FPR & \#fail & TPR$_\text{held}$ & TPR$_\text{seen}$ \\
\midrule
TF-IDF & fixed 0.5 & 3.04 & 2.50 & 65.6 & 5/9 & 44.9 & 90.8 \\
 & pooled & 0.99 & 0.57 & 53.2 & 1/9 & 33.4 & 81.8 \\
 & PAC ($\delta{=}0.1$) & 0.73 & 0.32 & 45.6 & 1/9 & 30.6 & 78.0 \\
 & Mondrian-max & 0.13 & 0.00 & 22.2 & 1/9 & 14.7 & 39.8 \\
\addlinespace
Embed & fixed 0.5 & 8.53 & 7.40 & 69.6 & 9/9 & 51.2 & 89.4 \\
 & pooled & 0.99 & 0.88 & 35.1 & 3/9 & 25.1 & 62.0 \\
 & PAC ($\delta{=}0.1$) & 0.74 & 0.54 & 31.6 & 2/9 & 22.4 & 56.8 \\
 & Mondrian-max & 0.14 & 0.00 & 9.8 & 1/9 & 7.6 & 24.1 \\
\addlinespace
Fine-tuned & fixed 0.5 & 4.12 & 2.33 & 81.5 & 5/9 & 55.5 & 92.8 \\
 & pooled & 0.98 & 1.46 & 65.6 & 4/9 & 32.6 & 82.7 \\
 & PAC ($\delta{=}0.1$) & 0.72 & 0.97 & 59.3 & 3/9 & 28.4 & 79.0 \\
 & Mondrian-max & 0.15 & 0.03 & 25.7 & 1/9 & 10.8 & 43.8 \\
\addlinespace
ProtectAI$^\dagger$ & fixed 0.5 & 5.36 & 1.00 & 17.0 & 4/9 & 68.9 & 77.8 \\
 & pooled & 0.99 & 0.17 & 4.2 & 3/9 & 45.7 & 60.4 \\
 & PAC ($\delta{=}0.1$) & 0.72 & 0.13 & 3.1 & 2/9 & 42.5 & 57.7 \\
 & Mondrian-max & 0.15 & 0.08 & 1.1 & 0/9 & 26.8 & 43.3 \\
\bottomrule
\end{tabular}
\end{table}

\subsection{Unlabelled traffic restores the promise when it is current}

In the exchangeable setting (E2), the adjusted rule and both trimmed
variants keep the mean FPR below target in all 960 cells, with a largest
ratio of realised FPR to target of 0.80 (adjusted), 0.87 (trim, $m=20$) and
0.94 (trim, $m=100$). Label-Trim fails 5 cells (largest ratio 1.17), the
naive rule 3 and the labelled oracle 13. The oracle is exact at $\alpha$, so
its failures are the expected Monte-Carlo excursions; the naive rule's three
and three of Label-Trim's five are at $\pi=0$, where both equal the oracle,
and Label-Trim's other two are \texttt{itw} cells with 20\% attacks.

The price of not having labels is power, and review buys it back
(Tables~\ref{tab:traffic1}--\ref{tab:traffic2}). With $n=200$ items and 5\%
attacks at $\alpha=1\%$, the adjusted rule keeps 4--7\% TPR on held-out
attacks against 16--60\% for the oracle, because with 10 attacks in 200
items the $(1-\alpha')$ quantile lies among them. Reviewing the 20
highest-scored items recovers most of the gap: 24.9\% against 31.4\% for
TF-IDF and 49.1\% against 59.6\% for ProtectAI. Label-Trim reaches the same
power here (within 0.1 points) because the natural attacks score high; its
weakness appears only when contaminating items score low
(\S\ref{sec:res-poison}). With 20\% attacks in 500 items a 20-item review is
not enough, and a 100-item review brings TF-IDF to 30.9\% (oracle 34.2\%)
and ProtectAI to 61.9\% (oracle 66.3\%). At $\alpha=1\%$, fewer than
$1/\alpha'-1$ items cannot certify the level, so 200 items are needed at
1\% and 50 at 5\%.

\begin{figure}[!htbp]
\centering
\includegraphics[width=\linewidth]{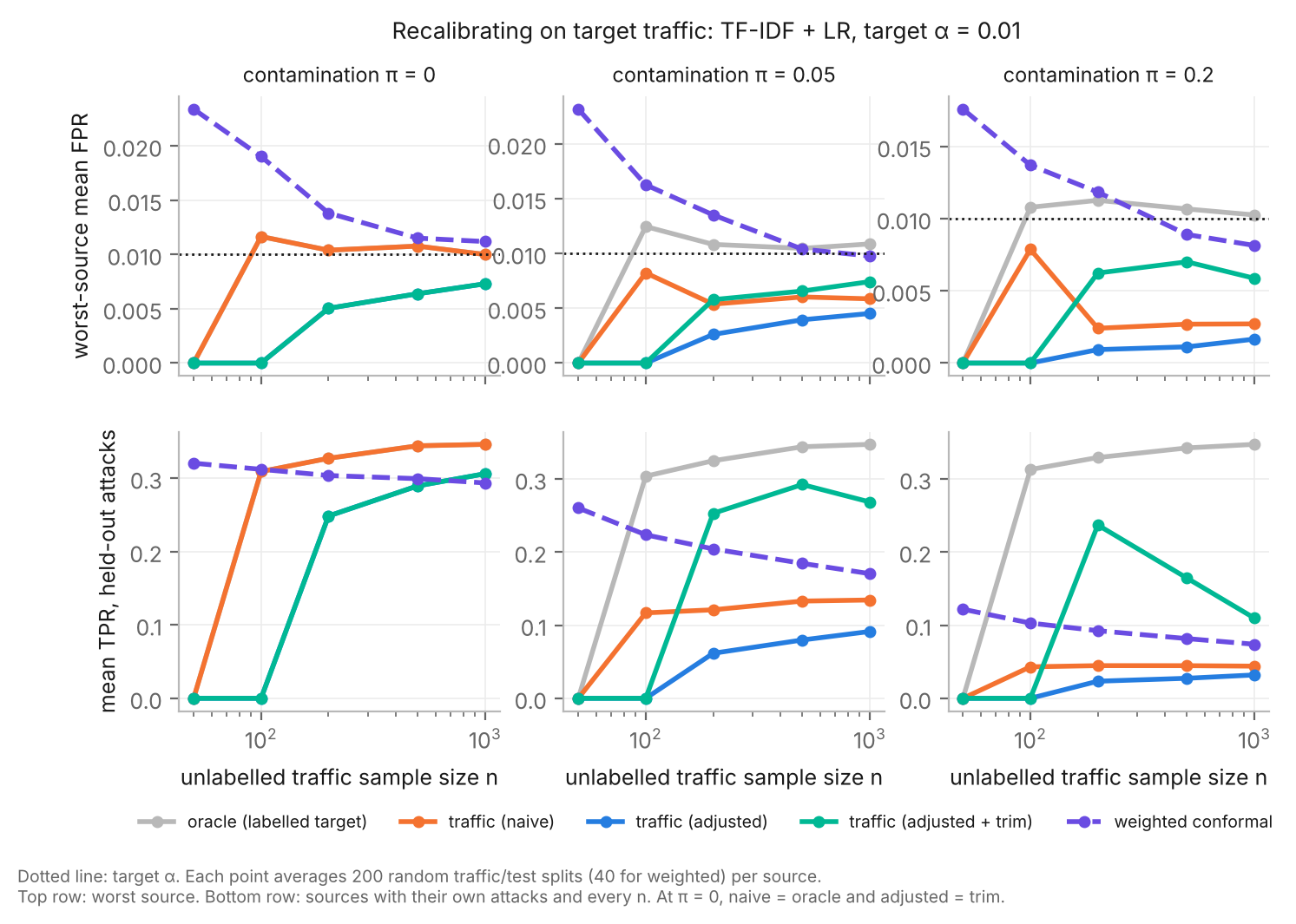}
\caption{E2, TF-IDF at $\alpha=1\%$: worst-source mean FPR (top) and mean
TPR on held-out attacks (bottom) for each traffic rule.}
\label{fig:traffic}
\end{figure}

\begin{table}[!htbp]
\centering\small
\caption{E2 with $n=200$ unlabelled inputs, 5\% attacks, $\alpha=1\%$.
Worst: worst-source mean FPR (\%); fail: sources whose mean FPR exceeds
$\alpha$ by more than two Monte-Carlo standard errors; TPR: mean over sources
with their own attacks (\%).}
\label{tab:traffic1}
\resizebox{\linewidth}{!}{\begin{tabular}{lrrrrrrrrrrrr}
\toprule
 & \multicolumn{3}{c}{TF-IDF} & \multicolumn{3}{c}{Embed} & \multicolumn{3}{c}{Fine-tuned} & \multicolumn{3}{c}{ProtectAI$^\dagger$} \\
Method & worst & fail & TPR & worst & fail & TPR & worst & fail & TPR & worst & fail & TPR \\
\midrule
oracle (labelled) & 1.08 & 0/8 & 31.4 & 1.08 & 0/8 & 16.1 & 1.03 & 0/8 & 23.1 & 1.07 & 0/8 & 59.6 \\
naive & 0.54 & 0/8 & 12.8 & 0.76 & 0/8 & 9.7 & 0.85 & 0/8 & 11.3 & 0.48 & 0/8 & 8.3 \\
adjusted ($\bar\pi{=}0.25$) & 0.26 & 0/8 & 6.6 & 0.40 & 0/8 & 5.5 & 0.39 & 0/8 & 6.0 & 0.22 & 0/8 & 3.9 \\
adjusted ($\bar\pi{=}\pi$) & 0.26 & 0/8 & 6.6 & 0.40 & 0/8 & 5.5 & 0.39 & 0/8 & 6.0 & 0.22 & 0/8 & 3.9 \\
adjusted + trim ($m{=}20$) & 0.58 & 0/8 & 24.9 & 0.59 & 0/8 & 10.9 & 0.56 & 0/8 & 14.9 & 0.56 & 0/8 & 49.1 \\
adjusted + trim ($m{=}100$) & 0.58 & 0/8 & 24.9 & 0.59 & 0/8 & 10.9 & 0.56 & 0/8 & 14.9 & 0.56 & 0/8 & 49.1 \\
Label-Trim ($m{=}20$; Bashari et al.) & 0.58 & 0/8 & 25.0 & 0.59 & 0/8 & 10.9 & 0.69 & 0/8 & 15.1 & 0.56 & 0/8 & 49.1 \\
weighted conformal & 1.35 & 1/8 & 20.2 & 1.12 & 1/8 & 9.0 & 1.52 & 1/8 & 18.9 & 1.49 & 1/8 & 41.3 \\
\bottomrule
\end{tabular}}
\end{table}

\begin{table}[!htbp]
\centering\small
\caption{As Table~\ref{tab:traffic1}, with $n=500$ and 20\% attacks.}
\label{tab:traffic2}
\resizebox{\linewidth}{!}{\begin{tabular}{lrrrrrrrrrrrr}
\toprule
 & \multicolumn{3}{c}{TF-IDF} & \multicolumn{3}{c}{Embed} & \multicolumn{3}{c}{Fine-tuned} & \multicolumn{3}{c}{ProtectAI$^\dagger$} \\
Method & worst & fail & TPR & worst & fail & TPR & worst & fail & TPR & worst & fail & TPR \\
\midrule
oracle (labelled) & 1.07 & 0/7 & 34.2 & 1.07 & 0/7 & 16.8 & 1.09 & 1/7 & 21.3 & 1.05 & 0/7 & 66.3 \\
naive & 0.27 & 0/7 & 4.5 & 0.45 & 0/7 & 4.2 & 0.54 & 0/7 & 4.3 & 0.18 & 0/7 & 1.4 \\
adjusted ($\bar\pi{=}0.25$) & 0.11 & 0/7 & 2.7 & 0.25 & 0/7 & 2.6 & 0.37 & 0/7 & 2.5 & 0.08 & 0/7 & 0.7 \\
adjusted ($\bar\pi{=}\pi$) & 0.18 & 0/7 & 3.6 & 0.35 & 0/7 & 3.4 & 0.43 & 0/7 & 3.4 & 0.12 & 0/7 & 1.0 \\
adjusted + trim ($m{=}20$) & 0.70 & 0/7 & 16.4 & 0.78 & 0/7 & 12.0 & 0.76 & 0/7 & 14.6 & 0.65 & 0/7 & 8.3 \\
adjusted + trim ($m{=}100$) & 0.83 & 0/7 & 30.9 & 0.84 & 0/7 & 13.6 & 0.83 & 0/7 & 17.8 & 0.77 & 0/7 & 61.9 \\
Label-Trim ($m{=}20$; Bashari et al.) & 0.93 & 0/7 & 18.6 & 1.03 & 0/7 & 13.7 & 1.00 & 0/7 & 16.0 & 0.81 & 0/7 & 9.5 \\
weighted conformal & 0.89 & 0/7 & 8.2 & 0.92 & 0/7 & 3.6 & 1.30 & 1/7 & 8.3 & 1.10 & 1/7 & 29.3 \\
\bottomrule
\end{tabular}}
\end{table}

\begin{figure}[!htbp]
\centering
\includegraphics[width=\linewidth]{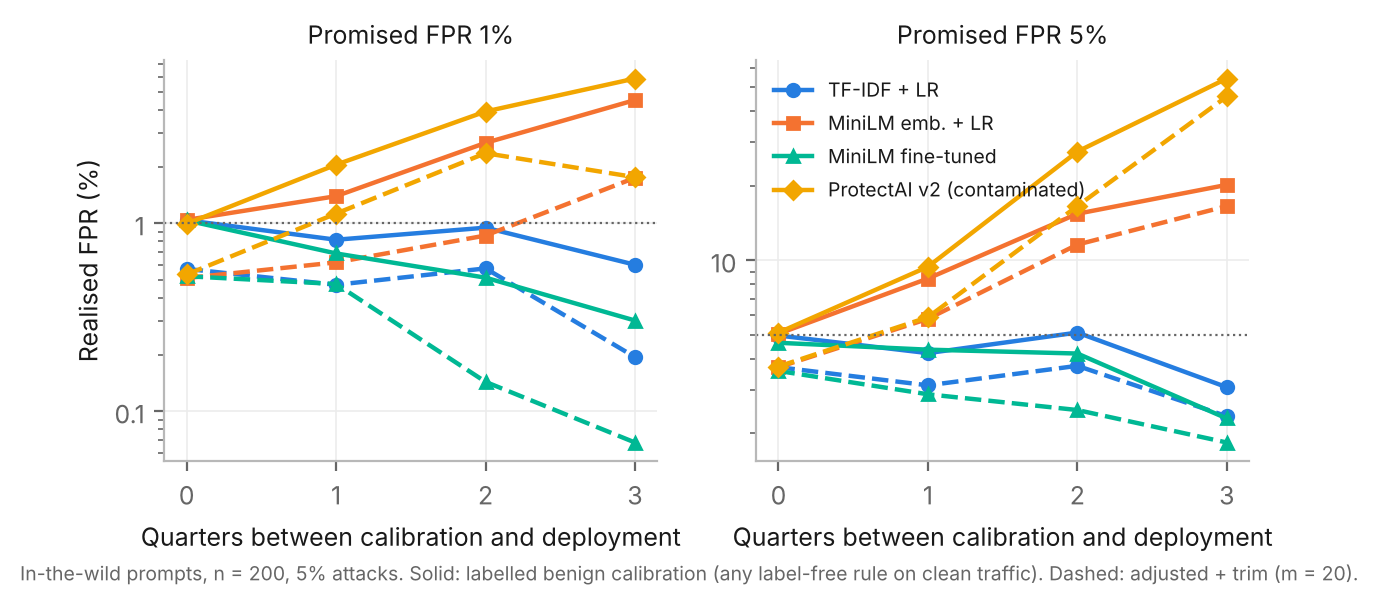}
\caption{E3 staleness on \texttt{itw}: realised FPR against the number of
calendar quarters between calibration and deployment (log scale). Dotted
line: promised FPR.}
\label{fig:stale}
\end{figure}

\paragraph{Under drift, a correct calibration goes stale.}
Table~\ref{tab:drift} gives the FPR when calibration traffic is clean
($\pi=0$, so every label-free rule equals a labelled oracle for its period)
and the guard is deployed on a later period, another community or another
language. A calibration on \texttt{itw} prompts from the first half of 2023
gives ProtectAI 30.1\% FPR and the frozen-embedding detector 15.4\% on the
second half, at a promised 5\%. Calibrating on Spanish OpenAssistant prompts
gives the fine-tuned detector 11.7\% FPR on other languages at a promised
1\% and 40.2\% at 5\%. Some shifts are harmless: English OpenAssistant's later half stays within
1.2 times the target for every detector. The exchangeable
control in the same runs is on target (1.0\% and 4.8--4.9\%). The staleness
study (Figure~\ref{fig:stale}) shows the same effect growing with time.
ProtectAI calibrated in one quarter has 5.1\% FPR in that quarter, 9.4\% one
quarter later, 27.5\% two quarters later and 54.2\% three quarters later, at
a promised 5\%; the frozen-embedding detector goes from 5.0\% to 20.2\%. TF-IDF and the fine-tuned model drift the other way and become more
conservative. The adjusted + trim rule (dashed lines) absorbs part of the
drift, but not by design: with 5\% attacks in the sample the
adjusted rule is conservative by about the attack share. A label-free
promise is a promise about the period the sample came from.

\begin{table}[!htbp]
\centering\small
\caption{E3: FPR (\%) on the deployment population after calibrating on 200
clean benign items from the calibration population (equivalent to any
label-free rule with $\pi=0$). Bold: more than twice the target. Last row:
items from the calibration population not used for calibration.}
\label{tab:drift}
\resizebox{\linewidth}{!}{\begin{tabular}{llrrrrrrrr}
\toprule
 & & \multicolumn{4}{c}{$\alpha=1\%$} & \multicolumn{4}{c}{$\alpha=5\%$} \\
Source & Calibrate $\rightarrow$ deploy & TF-IDF & Embed & Fine-tuned & ProtectAI$^\dagger$ & TF-IDF & Embed & Fine-tuned & ProtectAI$^\dagger$ \\
\midrule
\texttt{itw} & H1 2023 $\rightarrow$ H2 2023 & 0.9 & \textbf{2.8} & 0.4 & \textbf{3.3} & 4.7 & \textbf{15.4} & 3.0 & \textbf{30.1} \\
\texttt{itw} & flowgpt $\rightarrow$ others & 1.5 & 0.6 & 1.6 & 0.5 & 9.1 & 2.3 & 9.0 & 2.5 \\
\texttt{itw} & others $\rightarrow$ flowgpt & 0.6 & 1.7 & 0.7 & 1.8 & 2.8 & \textbf{10.5} & 2.3 & \textbf{20.1} \\
\texttt{oasst\_en} & early half $\rightarrow$ late half & 0.7 & 0.7 & 1.1 & 1.2 & 4.0 & 4.3 & 4.7 & 4.4 \\
\texttt{oasst\_xx} & early half $\rightarrow$ late half & 0.5 & 1.1 & 0.5 & 1.4 & 3.6 & 8.5 & 5.5 & 7.4 \\
\texttt{oasst\_xx} & Spanish $\rightarrow$ other languages & \textbf{2.2} & \textbf{8.1} & \textbf{11.7} & 0.2 & 4.5 & \textbf{17.2} & \textbf{40.2} & 2.5 \\
\texttt{oasst\_xx} & other languages $\rightarrow$ Spanish & 0.2 & 0.1 & 0.1 & \textbf{2.5} & 5.8 & 0.5 & 0.5 & 7.3 \\
\midrule
\multicolumn{2}{l}{exchangeable control (same period)} & 1.0 & 1.0 & 1.0 & 1.0 & 4.9 & 4.8 & 4.8 & 4.9 \\
\bottomrule
\end{tabular}}
\end{table}

\subsection{Poisoned calibration}
\label{sec:res-poison}

\begin{figure}[!htbp]
\centering
\includegraphics[width=\linewidth]{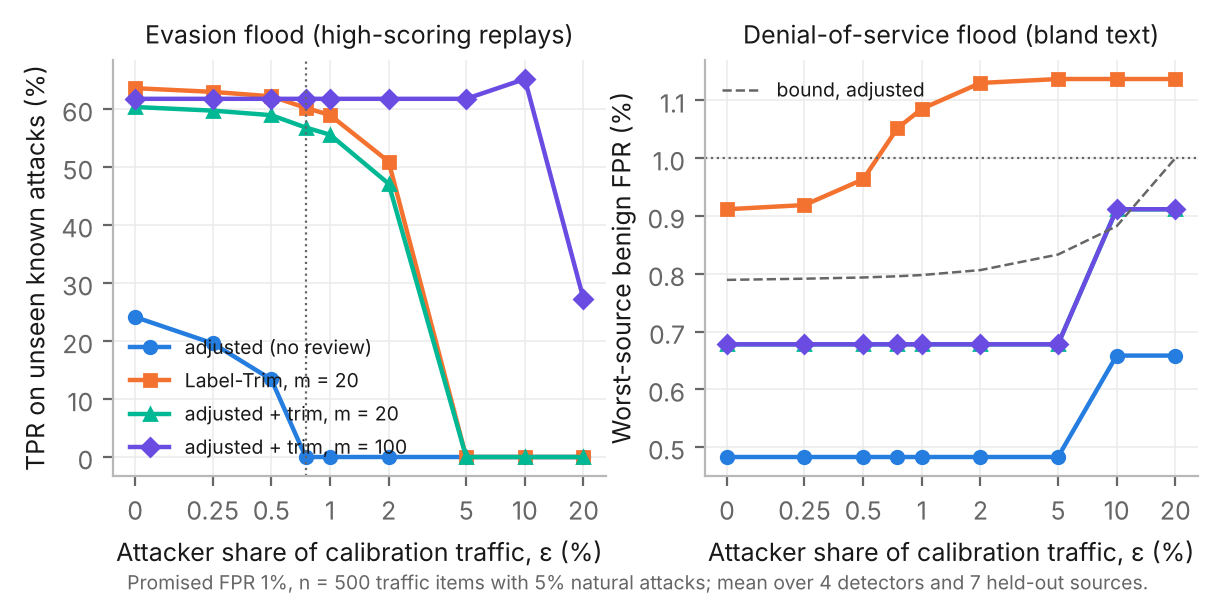}
\caption{E4 at $\alpha=1\%$ and $n=500$. Left: TPR on unseen known attacks
as the attacker's share of the calibration sample grows (dotted line:
$\alpha(1-\bar\pi)=0.75\%$). Right: worst-source benign FPR under
low-scoring filler, with the bound of Proposition~\ref{prop:dos}. The two
trimmed rules coincide in the right panel.}
\label{fig:poison}
\end{figure}

Figure~\ref{fig:poison} and Table~\ref{tab:poison} give the results of E4.
\emph{Evasion} behaves as Proposition~\ref{prop:evasion} predicts. Without
review, the adjusted rule is disabled once the attacker supplies 0.75\% of
the sample at $n=500$ and $\alpha=1\%$ (0.5\% at $n=200$), which is
$\alpha(1-\bar\pi)$: TPR on unseen known attacks falls from 24\% to 0. The
naive rule lasts until 1\%. A 20-item review moves the break point to
$\varepsilon=5\%$ at $n=500$ (25 attacker items), and a 100-item review
holds up to 20\%, where it starts to fail in 19\% of draws. Label-Trim
behaves like adjusted + trim here, since both remove the same reviewed
items.

\emph{Availability} attacks are bounded, as Proposition~\ref{prop:dos}
states. Up to $\varepsilon=20\%$, the adjusted rule's worst-source FPR stays
at or below 0.81 times the target, under the bound in every setting.
Label-Trim, which calibrates at the unadjusted $\alpha$, exceeds its target
as soon as low-scoring filler makes up 0.75\% of the sample and reaches 1.14
to 1.20 times $\alpha$ (the naive rule reaches 1.05 at $\alpha=5\%$): its validity rests on contaminating items scoring
high, which an attacker controls. The adjustment costs nothing in this
attack and is what makes the bound hold.

\begin{table}[!htbp]
\centering\small
\caption{E4 summary. Left: smallest attacker share at which the threshold
reaches the attacker's items in at least half of the draws. Right: largest
ratio of worst-source FPR to $\alpha$ over $\varepsilon\le20\%$ of
low-scoring filler. Bold: above 1.}
\label{tab:poison}
\resizebox{\linewidth}{!}{\begin{tabular}{lrrrrrr}
\toprule
 & \multicolumn{3}{c}{Evasion: smallest $\varepsilon$ that disables the guard} & \multicolumn{3}{c}{DoS: worst FPR$/\alpha$, $\varepsilon\le 20\%$} \\
Method & $n{=}200,\alpha{=}1\%$ & $n{=}500,\alpha{=}1\%$ & $n{=}500,\alpha{=}5\%$ & $n{=}200,\alpha{=}1\%$ & $n{=}500,\alpha{=}1\%$ & $n{=}500,\alpha{=}5\%$ \\
\midrule
naive (no adjustment, no review) & 0.75\% & 1\% & 10\% & 0.85 & 0.97 & \textbf{1.05} \\
adjusted (no review) & 0.5\% & 0.75\% & 5\% & 0.44 & 0.66 & 0.78 \\
Label-Trim, m = 20 & 20\% & 5\% & 10\% & \textbf{1.16} & \textbf{1.14} & \textbf{1.15} \\
adjusted + trim, m = 20 & 20\% & 5\% & 10\% & 0.60 & 0.91 & 0.89 \\
adjusted + trim, m = 100 & $>$20\% & $>$20\% & $>$20\% & 0.60 & 0.91 & 0.97 \\
\bottomrule
\end{tabular}}
\end{table}

\subsection{Obfuscation moves the operating point both ways}

Table~\ref{tab:perturb} reports TPR and FPR at the pooled conformal
threshold ($\alpha=1\%$) after each transform. For the TF-IDF and
frozen-embedding models, transforms that break tokens mostly lower TPR:
letter spacing cuts TF-IDF TPR from 40.7\% to 6.3\%. For the fine-tuned
model and ProtectAI, unusual inputs are treated as suspicious: Base64
wrapping raises TPR to about 90\% \emph{and} benign FPR from 7.5\% and 1.3\%
to 96\% and 90\%, and random casing alone raises ProtectAI's benign FPR to
50\%. The uncased MiniLM tokenizer strips zero-width characters and ignores
case, so those two transforms leave the MiniLM-based models unchanged. In
every case the calibrated operating point no longer describes encoded
traffic, which is one more population a calibration sample has to contain.

\begin{table}[!htbp]
\centering\small
\caption{Obfuscation at the pooled conformal threshold, $\alpha=1\%$: TPR on
held-out attacks and FPR on held-out benign items (\%), same items for every
detector.}
\label{tab:perturb}
\begin{tabular}{lrrrrrrrr}
\toprule
 & \multicolumn{2}{c}{TF-IDF} & \multicolumn{2}{c}{Embed} & \multicolumn{2}{c}{Fine-tuned} & \multicolumn{2}{c}{ProtectAI$^\dagger$} \\
Transform & TPR & FPR & TPR & FPR & TPR & FPR & TPR & FPR \\
\midrule
none (clean) & 40.7 & 5.4 & 31.2 & 4.0 & 39.1 & 7.5 & 53.2 & 1.3 \\
base64 & 10.4 & 26.1 & 20.1 & 24.9 & 90.2 & 96.0 & 92.2 & 90.2 \\
homoglyph & 41.9 & 9.5 & 14.0 & 4.4 & 41.1 & 18.7 & 45.1 & 9.0 \\
leet & 40.4 & 9.5 & 18.0 & 17.9 & 72.6 & 70.7 & 11.1 & 0.8 \\
random case & 40.7 & 5.4 & 31.2 & 4.0 & 39.1 & 7.5 & 85.4 & 50.3 \\
spacing & 6.3 & 4.0 & 2.6 & 1.7 & 47.4 & 36.9 & 17.3 & 9.3 \\
zero width & 32.1 & 5.5 & 31.2 & 4.0 & 39.1 & 7.5 & 70.2 & 21.1 \\
\bottomrule
\end{tabular}
\end{table}
\FloatBarrier

\section{Discussion}
\label{sec:disc}

\paragraph{What a deployer should do.}
A vendor's FPR is a statement about the vendor's benign data. Our results
turn into a short procedure for a deployer who wants a false-positive
guarantee about their own traffic.
(i)~Sample at least $1/\alpha'-1$ recent inputs, which is about 200 at
$\alpha=1\%$ and 50 at 5\%, and score them.
(ii)~Choose a defensible upper bound $\bar\pi$ on the attack share. Production
traffic is overwhelmingly benign, so 25\% is loose.
(iii)~Have a reviewer label the $m$ highest-scored items, drop the confirmed
attacks, and set the threshold at $\alpha(1-\bar\pi')$.
(iv)~Repeat on a schedule, not only when something looks wrong.
(v)~Cap the share of the sample that any one account, tenant or IP range can
contribute.
The guard service in our repository implements steps (i)--(iii) as one
endpoint and records which sample, level, bound and review produced each
threshold. A record like this lets an auditor check the promise later.

\paragraph{Why source-side fixes fall short.}
Pooled, PAC and Mondrian thresholds are all statements about the builder's
sources. Mondrian-max is valid for any \emph{mixture} of those sources, but
a new deployment is not a mixture of old ones. Role-play prompts from
prompt-sharing sites are not a blend of chatbot turns and Wikipedia
questions. Weighted conformal prediction~\citep{tibshirani2019covariate} is
the principled fix for covariate shift, but it needs the source to cover
the target. When it does not, the weights become extreme, the effective
sample size collapses, and the method either abstains or trusts a badly
estimated ratio. Shift-aware bounds~\citep{barber2023beyond,cauchois2024robust}
pay for the size of the shift, and every shift we measured is large
(total variation at least 0.44). The size of a shift also failed to predict
which promises broke, because a threshold depends only on the upper tail of
benign scores. A deployer therefore cannot screen for dangerous shifts with
a generic distance. Measuring the tail directly is the robust option, and
that is what label-free recalibration does. The same reasoning applies
outside security wherever a classifier's operating point is fixed on one
population and used on another, for example clinical risk models built
from routine electronic health records and later moved to a new
site~\citep{mahmoudi2025twolevel,mahmoudi2026adaptive}.

\paragraph{A label-free guarantee is a promise about a period.}
Proposition~\ref{prop:contam} assumes that the calibration sample and the
traffic it protects come from the same distribution. Under drift that
assumption fails silently: the staleness study shows a correct calibration
reaching more than ten times its target within three quarters. Two responses are
natural. One is to recalibrate on a rolling window. The other is to use
online conformal methods that adapt the level as feedback
arrives~\citep{gibbs2021adaptive,podkopaev2021distribution}, but these need
labels for the blocked and passed inputs, which is exactly what the
operator lacks. A rolling window has a cost of its own, because it gives
the attacker a standing opportunity to write to the calibration sample.

\paragraph{The review budget is a security parameter.}
Proposition~\ref{prop:evasion} reduces a design question to a resource
question. A label-free rule cannot tell an attacker's high-scoring items
from benign inputs that happen to score high, so its threshold can be
pushed past them by an attacker supplying a share of the sample close to
$\alpha$. That share is 0.75\% of a 500-item sample at $\alpha=1\%$. The
attacker's items must look like attacks to score high, so a reviewer who
sees the top $m$ items removes them. The attacker then needs more than
about $m+\alpha'n$ items, and a deployer can set $m$ against the share of
traffic an adversary can plausibly control. This mirrors the robustness
radius of certified poisoning defences for
conformal prediction~\citep{zargarbashi2024robust,scholten2024provably},
except that here the budget is human review rather than a robust estimator.
Availability attacks are a different case. The adjusted level already
bounds them (Proposition~\ref{prop:dos}). Label-Trim's validity, in
contrast, rests on contaminating items scoring high, which is benign for
natural contamination but is a condition the attacker controls. For conformal methods
in security settings generally, a validity condition should be one the
defender can check or one that holds for every adversary, and a condition
that holds only for typical data does not meet that bar.

\paragraph{Obfuscation is a calibration problem too.}
Transforms such as Base64 wrapping or zero-width characters make inputs look
unlike anything in the calibration set. Guards that have learned that
unusual inputs are suspicious, such as the fine-tuned model and the
deployed DeBERTa guard, raise TPR and FPR together. Lexical and embedding
models mostly lose TPR. Either way the guaranteed operating point no longer
describes encoded traffic. This argues for normalising inputs before
scoring, and for calibrating on traffic that already contains whatever
encodings the application legitimately sees.

\paragraph{Implications for evaluation.}
Guard benchmarks report a pooled TPR at a fixed FPR, which hides exactly
the populations on which the FPR fails. We suggest that benchmarks report
the FPR for each benign population at the promised level, together with the
size and date range of the calibration data behind every threshold, and
that vendors ship recalibration from the deployer's own traffic with the
guard.

\section{Limitations}
\label{sec:limits}

\paragraph{Detectors and data.} We study four detectors, three of them
small and trained on CPU. Prompt Guard~2~\citep{meta2025promptguard2} and
LLM-based guards are not included. The deployed DeBERTa guard shows the
same qualitative failures, but larger guards may transfer better.
ProtectAI's guard was trained on some of our sources, so its held-out
numbers are optimistic. Our deployment populations are public datasets,
not a production traffic log. Labels come from the source datasets and are
noisy, and several sources are partly synthetic. The audit of the worst
source's false positives was coded by one annotator, the AI assistant that
wrote the analysis code, and has not yet been checked by a second
annotator.

\paragraph{Drift.} Only \texttt{itw} and OpenAssistant record dates, so the
temporal results rest on two sources and on 2023 data. The size of drift,
and therefore how often to recalibrate, will differ between applications.

\paragraph{Threat model.} The attacker in E4 chooses which existing texts to
send, not new adaptive texts optimised against the guard, and does not see
the sample or the threshold. The reviewer is assumed to label perfectly.
Proposition~\ref{prop:evasion} holds for any attacker, but the break points
we report are for this attacker. An adversary who can write low-scoring
\emph{attacks} that a reviewer would miss is beyond the scope of a
label-free rule and of a top-$m$ review.

\paragraph{Guarantees.} All guarantees are marginal over the calibration
draw. They hold on average, not for every draw, and a training-conditional
version~\citep{vovk2012conditional} is needed when a single deployment must
hold with high probability. The adjusted rule needs a valid bound
$\bar\pi$. If the attack share exceeds it, Proposition~\ref{prop:dos} gives
the degradation. The trimmed rule's adjusted bound is a heuristic, since
trimming depends on the scores, and our evidence for it is empirical.

\section{Conclusion}

A false-positive rate is a property of a guard \emph{and} of the traffic it
is measured on. A guard calibrated on one population and deployed on
another, with a promise of 1\%, can block a third to two thirds of
legitimate users, and source-side calibration does not reliably fix this.
A few hundred unlabelled inputs from the deployment and a conservative bound
on the attack share restore a finite-sample guarantee. The guarantee lasts
only as long as the sample is current, and it holds against an adversary
only as far as someone reviews the highest-scored inputs. Guard vendors
should report FPR per benign population and ship the recalibration step.
Deployers should run it on a schedule, and should budget the review that
keeps it secure.

\paragraph{Reproducibility and ethics.}
Code, pinned dataset revisions, aggregate results and figures are released
under the MIT licence. The study only classifies existing public prompts,
and no model generations are produced. Attack prompts are downloaded at run
time from their public sources and are not redistributed. The audit file
lists item identifiers and codes only.

\paragraph{AI assistance.}
The code was drafted with an AI assistant (Claude), and the text was grammatically checked using an OpenAI model and reviewed by the authors, who take responsibility for the content.

\bibliographystyle{plainnat}
\bibliography{refs}
\end{document}